\documentclass{article}
\usepackage[utf8]{inputenc}
\usepackage[T1]{fontenc}

\usepackage{geometry}
\usepackage{fancyhdr}
\usepackage{amsmath}
\usepackage{amssymb}
\usepackage{amsthm}
\usepackage{bm}

\usepackage{graphicx}
\usepackage{float}
\usepackage{appendix}
\usepackage{caption}
\usepackage{subcaption}
\usepackage{algpseudocode}
\usepackage{algorithm}

\usepackage{authblk}
\usepackage[numbers]{natbib}
\usepackage{url}

\theoremstyle{definition}

\newtheorem*{question}{Question}
\theoremstyle{plain}

\newcommand{\mc}[1]{\mathcal{#1}}

\newcommand{\paren}[1]{\left(#1\right)}
\newcommand{\sqrparen}[1]{\left[#1\right]}

\newcommand{\expval}[1]{\mathbb{E}\left[#1\right]}
\newcommand{\del}{\partial}

\title{Estimating counts and their uncertainty with generalized adjusted
probabilistic classify and count}

\author[1,2]{Andrew Baumgartner}
\author[1]{Jared C. Roach}
\author[1]{Alexandra Ralevski}
\author[1]{Sevda Molani}
\author[1]{Qi Wei}
\author[1]{Trust Odia}
\author[1,2]{Noa Rappaport}
\author[2,3]{Lance Pflieger}
\author[1,2,3]{Leroy Hood}
\author[4]{Peter Tarczy-Hornoch}
\author[1,4,*]{Jennifer Hadlock}
\affil[1]{Institute for Systems Biology, Seattle, WA, USA}
\affil[2]{Phenome Health, Seattle, WA, USA}
\affil[3]{Center for Phenomic Health, The Buck Institute for Research on Aging, Novato, CA, USA}
\affil[4]{Department of Biomedical Informatics and Medical Education, University of Washington, Seattle, WA, USA}
\affil[*]{Corresponding author: Jennifer Hadlock, jhadlock@isbscience.org}
\date{}

\begin{document}
\maketitle

\section*{Abstract}
Estimating the count or prevalence of a discrete class is a fundamental problem across science, medicine, policy, and industry. Applications include quantifying cancerous cells in a tissue, planning for screening outreach in population of patients at high risk for undiagnosed chronic disease, and risk-enriched sampling for  defects on an assembly line. Existing quantifier algorithms, such as adjusted probabilistic classify and count (APCC) and its variance-optimized form (APCCv), estimate only a single population-level prevalence. Applying that global prevalence to a specific stratum forces every subgroup to share the population average, undermining the real-world use of these algorithms for risk stratification. We introduce generalized adjusted probabilistic classify and count (GAPCC). GAPCC partitions the classifier score space into bins, estimates a local prevalence in each bin, and assigns a per-item adjusted probability to every item in each bin. By anchoring its total sum to the highly optimized estimate from APCCv, GAPCC preserves global accuracy while enabling count estimation and confidence intervals on arbitrary score-defined subsets. Most count estimation methods return a single point estimate, but real-world decisions frequently require additional information. In experiments to test the effects of prior-probability shift on simulated and real data, GAPCC reduces root mean squared error on targeted subsets by up to 15-fold compared to other algorithms. Confidence intervals developed from decomposition of uncertainty into calibration, global-prevalence, and statistical noise achieve near-nominal coverage for moderate-to-large subsets. For example, a healthcare organization with outreach capacity for the highest-risk subset of its population needs a count for that subset, with a confidence interval. Compatible with any binary probabilistic classifier, GAPCC provides a framework for count and uncertainty estimation under prior-probability shift while retaining binned calibration statistics that can be reweighted to handle covariate shift.

\section*{Introduction}

Principled approaches to estimating the count or prevalence of a discrete class have applications spanning many disciplines from science and medicine to economics and policy decision making. For example, one might need to count the number of cancerous cells in a tissue or determine how many patients are at high risk for new onset chronic disease. Others may need to find the number of children who would benefit from a reading intervention or the number of votes needed for a new ballot initiative. A good quantifier should be applicable to a wide variety of problems. Classical survey-sampling theory, consolidated in the mid-20th century \cite{Cochran1953}, provides estimators and sample-size rules for population counts, totals, and proportions. These and other statistical methods (e.g., binomial and Poisson-based approaches) for estimating counts and prevalences are useful when parameters are fixed and populations are invariant. However, most real-world counting situations involve differences between the population from which a model was built and the population to which it is applied. Such differences may include changes in class prevalences (label shift or prior probability shift), changes in feature distributions (covariate shift), and changes in the relationship between features and labels (concept shift).

Two simple and well known methods for such quantification tasks are \textit{classify and count} \cite{Forman2005} and \textit{probabilistic classify and count} (PCC) \cite{Bella2010}. The former builds a classification model, sets a threshold based on a model metric, and counts the number of samples whose classification probabilities fall above the threshold. This is sometimes known as ``hard thresholding''. The latter (``soft thresholding'') computes the counts by taking the sum of the classification probabilities. \textit{Adjusted probabilistic classify and count} (APCC) improves on PCC by adjusting counts based on true and false positive rates, which accommodates differences in class prevalence between the calibration and target populations, provided the class-conditional score distributions remain stable. APCC was introduced as the \textit{scaled probability average}\cite{Bella2010}. The variance-optimized form of APCC (APCCv) reduces the variance of the APCC estimate to the minimum attainable within the ratio family of estimators\cite{Tasche2019}. Related estimators correct label shift using a black-box classifier and its confusion matrix \cite{Lipton2018} or a ratio construction \cite{Vaz2019}. 

Modern counting often takes advantage of probability models trained by machine learning, and can range from relatively simple models such as regression to complex models like deep learning. Yet, regardless of how the underlying classifier is built, the need for a good quantification algorithm remains. More elaborate quantifiers have been proposed \cite{Milli2013, GonzlezCastro2013, Barranquero2013, Esuli2015, Perez-Mon, Ohsaki2017, Sei2021, Saerens2002}. However, many of these elaborations have little effect on count accuracy. For example, Ziegler and Czy\.z showed that the APCC, black-box-shift, and invariant-ratio estimators are closely related; they generalize their point estimates to the Bayesian setting and obtain credible intervals on the population prevalence vector while keeping estimates properly normalized \cite{Ziegler2024}. Other machine learning methods offer a tool for complex counting problems, but can yield biased estimates \cite{Gonzlez2017}, and do not perform substantially better than the simple models they were designed to replace \cite{Castao2023, Moreo2021}.

\begin{figure}[htbp]
\centering
\includegraphics[width=\textwidth]{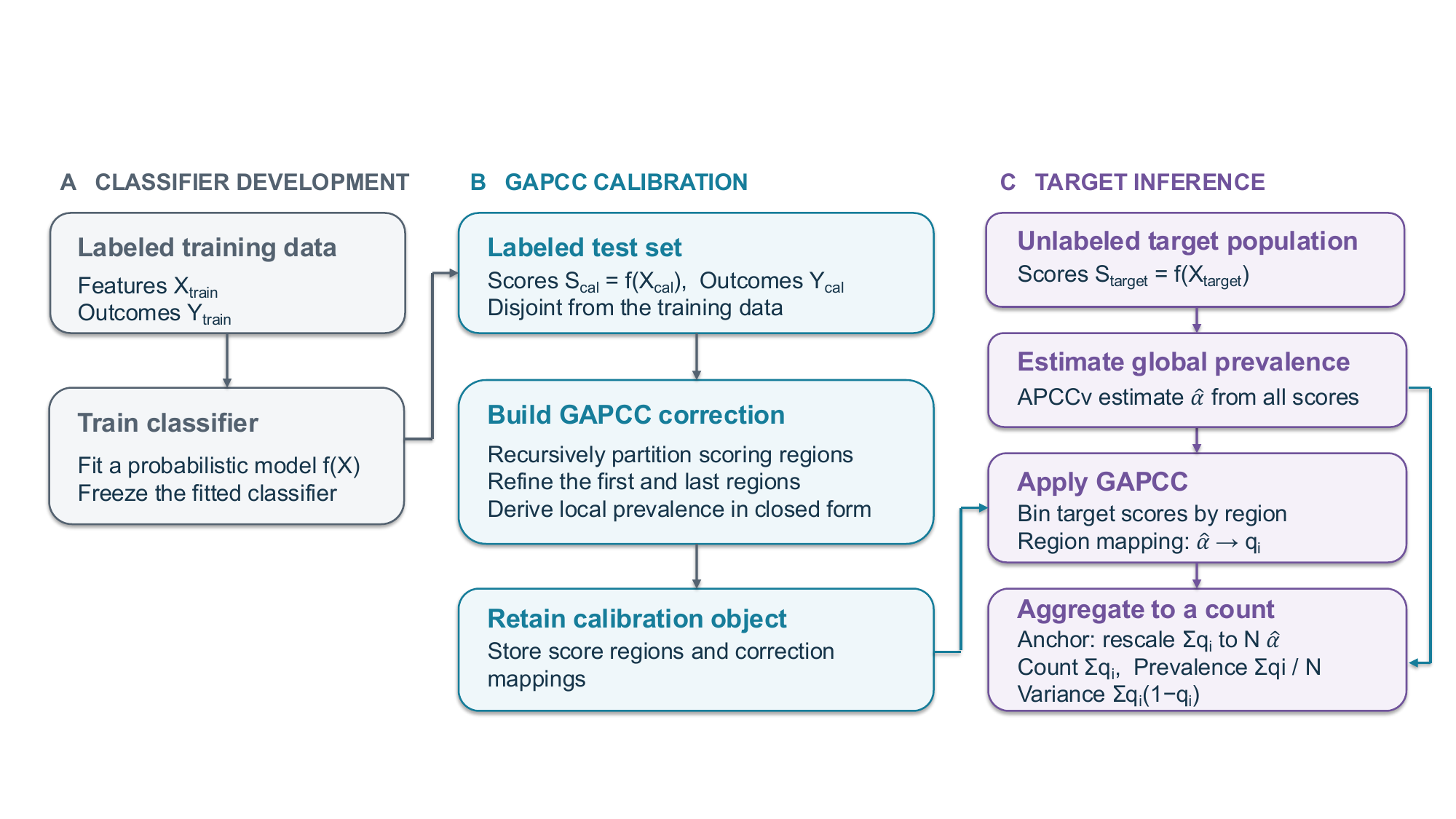}
\caption{Overview of the GAPCC procedure. \textbf{(A)} A probabilistic
classifier $f$ is fit on labeled training data and then frozen; it is not
refit at any later stage. \textbf{(B)} The frozen classifier is applied to a
labeled test set disjoint from the training data. The score interval $[0,1]$
is partitioned recursively into regions, with the first and last regions
refined further, and within each region the local prevalence is obtained in
closed form from the calibration class-conditional bin masses as
$\alpha\pi^{(k)}_{1}/(\alpha\pi^{(k)}_{1} + (1-\alpha)\pi^{(k)}_{0})$, a function of the
global prevalence $\alpha$. The region boundaries and these functions are
stored as a calibration object. Labels are required here and only here.
\textbf{(C)} At inference the frozen classifier scores an unlabeled target
population. A single global prevalence $\hat{\alpha}^{new}$ is first estimated
from all target scores, by APCCv in the default configuration; each score is
then assigned to its region, and that region's stored function is evaluated at
$\hat{\alpha}^{new}$ to give the local prevalence entering
eq.~\eqref{eq:final_est_real}, yielding the adjusted probability $q_i$ for
every item. The $q_i$ are then rescaled so that $\sum_i q_i =
N\hat{\alpha}^{new}$, which anchors the population count to the APCCv estimate
while retaining the per-item structure; $\sum_i q_i(1-q_i)$ gives the variance
of the corresponding Poisson-Binomial count distribution. Because
$\hat{\alpha}^{new}$ is a population-level quantity, each $q_i$ depends on the
target set as a whole and not on $x_i$ alone.}\label{fig:workflow}
\end{figure}

We propose a simple and elegant addition to the APCC framework for counting: \textit{generalized adjusted probabilistic classify and count} (GAPCC). In short, rather than collapsing the classifier output to a single scalar early, GAPCC partitions the score range, estimates a local prevalence within each partition, and returns a per-item \textit{model adjusted probability} that corrects for imperfect model performance. GAPCC treats each individual prediction as a single Bernoulli trial, allowing us to calculate analytical confidence intervals. The population total is anchored to the APCCv estimate, so GAPCC reproduces the behavior of APCCv on the global population, while drastically improving estimates on arbitrary subpopulations, and the retained per-item structure supplies what a single scalar cannot: counts on arbitrary score-defined subsets of the target set. GAPCC is interpretable as a confusion matrix-adjusted version of APCC that allows for more flexible downstream analysis, while also having the strengths and robustness of APCC(v) (Figure~\ref{fig:workflow}). 

This approach (1) matches by construction the count-estimation accuracy of APCCv, (2) represents uncertainty through an explicit count distribution, (3) accommodates a wide range of probabilistic classifiers, and (4) enables accurate counts on subsets, which have substantial real-world importance both for counting members of either high-probability (``high risk'') and low-probability (``low risk'') subsets. These confidence intervals decompose into contributions from calibration-sample size, global prevalence estimation, and binomial count noise. To illustrate use cases for GAPCC and to test our workflow on real and synthetic datasets, we applied GAPCC to four scenarios: (1) synthetic Gaussian mixtures, (2) estimation of type 2 diabetes cases from a public CDC dataset under prior probability shift, (3) use of GAPCC to identify individuals at high risk for diabetes in a rural setting, and (4) estimation under covariate shift.

\section*{Results}
We demonstrate our method with the four experiments mentioned above: recovering true counts from a synthetic dataset consisting of overlapping multivariate Gaussian distributions, estimating type 2 diabetes prevalence in a population, estimating risk-stratified case counts in a rural population, and estimating counts under covariate shift instead of prior-probability shift. All of the models use the binary cross entropy as the loss function, as this ensures the model output is interpretable as a probability mass function over classes. Where Experiments 1 and 2 report the dispersion of an error across replicates, the stated uncertainty is a Monte Carlo standard error over the replicates of that design cell. Where a count interval is reported for a single deployment, as in Experiment 3, it is the interval of the Methods, built on the variance decomposition of eq.~\eqref{eq:var_decomp}.

\begin{figure}[htbp]
\centering
\includegraphics[width=\textwidth]{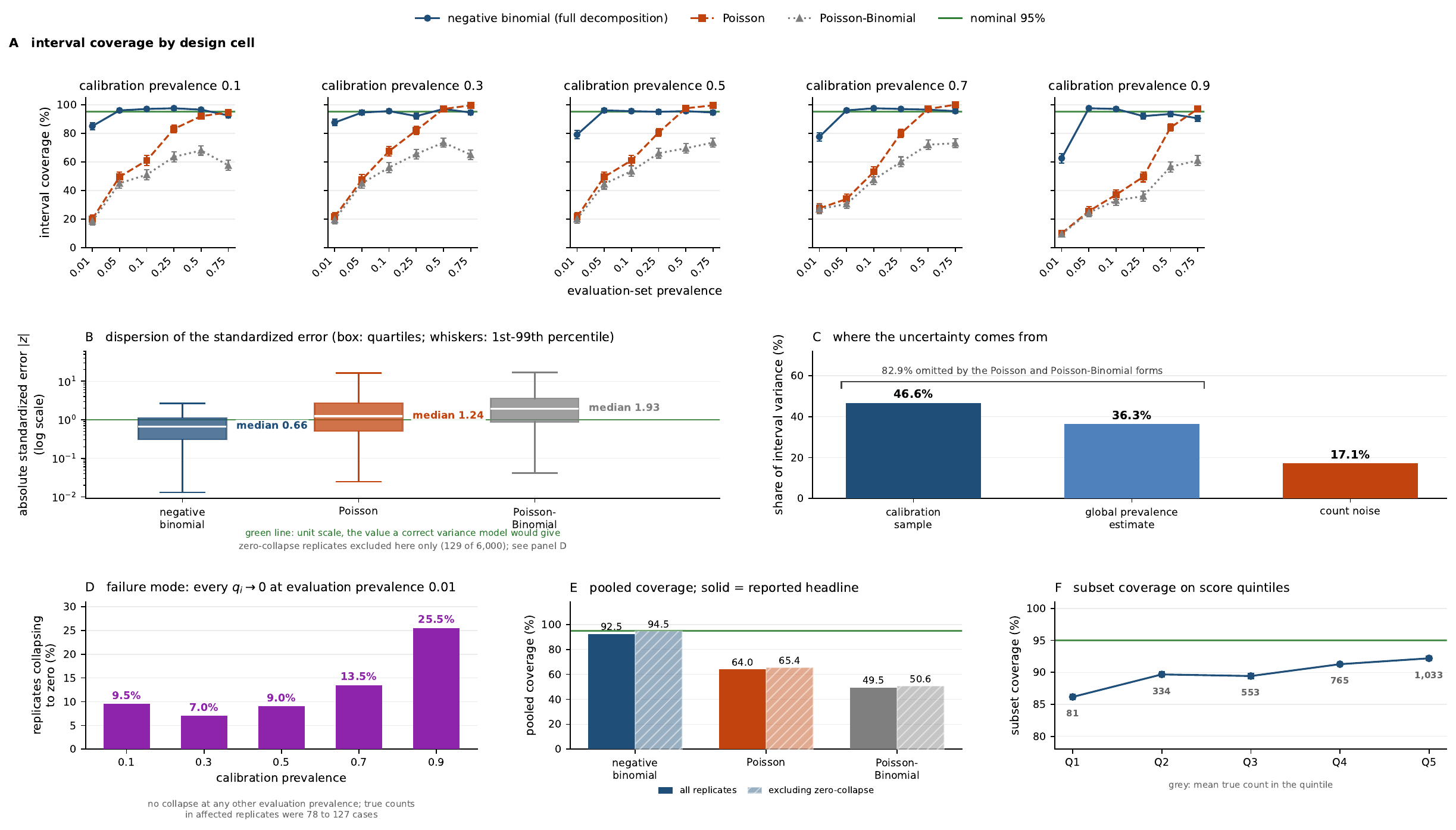}
\caption{Interval calibration for Experiment 1 on synthetic Gaussian data,
over 6{,}000 replicates across 30 design cells. \textbf{(A)} Empirical
coverage of the nominal 95\% interval as a function of evaluation-set
prevalence, with one sub-panel per calibration prevalence, under the three
count distributions available to the method: the negative binomial carried on
the full variance decomposition of eq.~\eqref{eq:var_decomp}, the Poisson, and
the Poisson-Binomial. Error bars are binomial standard errors on the
proportion over 200 replicates per cell. \textbf{(B)} Distribution of the
absolute standardized error, the discrepancy between the estimated and true
count divided by the standard deviation the interval model predicts for it, on
a logarithmic scale. A correct variance model places this quantity at unit
scale, marked in green; the two conditional forms are dispersed well above it.
Zero-collapse replicates are excluded from this panel only, because their
predicted standard deviation is degenerate rather than merely large.
\textbf{(C)} Share of total interval variance contributed by the finite
calibration sample, by estimation of the global prevalence, and by binomial
count noise. The first two terms are precisely what the Poisson and
Poisson-Binomial expressions omit, since both condition on fixed adjusted
probabilities. \textbf{(D)} Rate at which every adjusted probability collapsed
below $10^{-12}$, yielding a population estimate of effectively zero against
true counts of 78 to 127 cases. This occurred only at an evaluation prevalence
of 0.01 and became more frequent as the calibration prevalence rose.
\textbf{(E)} Coverage pooled over all cells, shown both as reported and with
the zero-collapse replicates removed; the solid bars are the figures quoted in
the text. \textbf{(F)} Coverage of the subset intervals on score quintiles of
the evaluation set, where the subset truth is also known exactly. Gray numerals
give the mean true count in each quintile; coverage degrades where that count
is small, in the same direction as in Experiment 3.}\label{fig:gaussian}
\end{figure}

\subsection*{Experiment 1: Count distributions on synthetic data}

The first experiment serves three purposes: it verifies our method on data with known ground truth, it establishes which of the three count distributions available to the method expresses uncertainty best, and it tests interval coverage on score-defined subsets. Because the data are synthetic, the true count is known in every replicate, for the population and for every subset of it.

We drew samples from two overlapping five-dimensional Gaussian distributions with covariance proportional to the identity: one of unit variance centered a distance of one from the origin, the other of variance three centered at the origin. The separation is smaller than the sum of the two standard deviations, so the classes overlap substantially and no classifier can separate them cleanly. We trained a histogram-based gradient-boosted tree ensemble (scikit-learn's \texttt{HistGradientBoostingClassifier} \cite{Pedregosa2011}) without hyperparameter tuning or cross-validation. The GAPCC correction was built on a calibration set
of 20{,}000 samples drawn at the calibration prevalence, and the estimate evaluated on 10{,}000 further samples drawn at a separate evaluation/deployment prevalence. We crossed five calibration prevalences (0.10 to 0.90) with six evaluation prevalences (0.01 to 0.75), giving 30 design cells, and ran 200 independent replicates in each, for 6{,}000 replicates with no failures. GAPCC partitioned the score range into 16.0 bins on average (range 8 to 23).

GAPCC recovered the true count across the grid: the mean signed error over all 6{,}000 replicates was $-0.3$ cases against counts of order $10^3$, and the median relative error was $-0.05\%$. This confirms that the construction in the Methods behaves as derived when the data-generating process is known. Two structural properties asserted in the Methods were also verified rather than assumed: no adjusted probability fell outside $[0,1]$ across 60 million per-item estimates, and the subset estimates summed to the anchored population total to within $2 \times 10^{-12}$ cases.

We then used this experiment to choose among the three count distributions the Methods makes available. For each replicate we formed a central 95\% interval around the GAPCC count estimate under each of
\begin{equation}\label{eq:three-variances}
\mathrm{Var}_{\text{PB}}[K] = \sum_i q_i(1 - q_i),
\qquad
\mathrm{Var}_{\text{Pois}}[K] = \sum_i q_i ,
\qquad
V_S = V_{\text{alea}} + V_{\text{deploy}} + V_{\text{cal}} ,
\end{equation}
where $q_i$ are the model-adjusted probabilities of eq.~\eqref{eq:final_est_real}, the first two expressions are the Poisson-Binomial and Poisson forms, and the third is the full decomposition of eq.~\eqref{eq:var_decomp} carried by a negative binomial as described in the Methods. We recorded whether each interval contained the true count. The negative binomial attained 92.5\% coverage against a nominal 95\%, the Poisson
64.0\%, and the Poisson-Binomial 49.5\% (Figure~\ref{fig:gaussian}A, E). The ordering was consistent rather than marginal: the negative binomial covered better than the Poisson-Binomial in all 30 of 30 cells (Wilcoxon signed-rank test \cite{Wilcoxon1945}, $p = 2 \times 10^{-9}$) and better than the Poisson in 22 of 30 ($p = 6 \times 10^{-5}$), and reached at least 90\% coverage in 25 of 30 cells where the Poisson reached it in 9 and the Poisson-Binomial in none.

The reason the first two fail is visible in the standardized error, which should have unit scale if the variance model is correct. Its median absolute value was 1.99 under the Poisson-Binomial and 1.28 under the Poisson, against 0.68 under the negative binomial (Figure~\ref{fig:gaussian}B). Both expressions in the first two terms of eq.~\eqref{eq:three-variances} describe only the Bernoulli sampling variation of the $N$ evaluated items conditional on fixed $q_i$; neither accounts for the uncertainty in the $q_i$ themselves, which inherit error from the estimated confusion matrices and local prevalence curves. That omitted term is the majority of the total: averaged over the grid, the finite calibration sample contributes 46.6\% of the interval variance and estimation of the global prevalence a further 36.3\%, leaving 17.1\% for the binomial count noise that is all the first two expressions represent (Figure~\ref{fig:gaussian}C). The practical conclusion is to use the negative binomial on the full decomposition, which is what our implementation does by default; the Poisson and Poisson-Binomial forms are reported here because they are the natural first choices and because the size of their shortfall quantifies how much of the uncertainty lies in the calibration rather than in the counting.

Coverage on the score quintiles, where the subset truth is known exactly, followed the same pattern we found in Experiment 3 regarding the deciles of a deployment panel: 92.2\% in the highest-scoring fifth (mean true count 1{,}033), 91.3\% and 89.4\% in the next two, and 86.2\% in the lowest-scoring fifth, where the mean true count is 81 and GAPCC carries a positive bias of 6.1 cases (Figure~\ref{fig:gaussian}F). Interval accuracy therefore degrades where the expected count is small, in the same direction and for the same reason as in Experiment 3, and the synthetic setting establishes that this is a property of the estimator rather than of any particular dataset.

One failure mode merits explicit report. In 129 of the 6{,}000 replicates (2.15\%) every adjusted probability collapsed to a value below $10^{-12}$, so the method returned a population estimate of effectively zero against a true count that ranged from 78 to 127 cases. Every such replicate occurred at the lowest evaluation prevalence of 0.01, and within that column the rate rose with the calibration prevalence, from 7.0\% at a calibration prevalence of 0.30 to 25.5\% at 0.90 (Figure~\ref{fig:gaussian}D). The mechanism is that a calibration set drawn at high prevalence places almost no negative-class mass in the low-scoring bins, so when the deployment set is almost entirely low-scoring the local prevalence estimates in the occupied bins are driven to zero and the anchoring step has no positive mass to rescale. These replicates are the dominant cause of the five cells in which negative-binomial coverage fell below 90\%, all of them at an evaluation prevalence of 0.01 and the worst at 62.5\%; excluding them raises pooled coverage from 92.5\% to 94.5\%. We report the unfiltered figure as the headline because a user cannot know in advance which replicate is affected, and we treat the collapse as a limitation of the current implementation rather than of the construction: a per-bin minimum-count criterion applied separately to each class would detect the condition and fall back to the global estimate, and is a specific target for the next version of the algorithm.

\subsection*{Experiment 2: CDC type 2 diabetes dataset}

For our second experiment, we leveraged the CDC Diabetes Health Indicators dataset obtained from the UCI Machine Learning Repository\cite{UCIrepo} (dataset ID 891; DOI: 10.24432/C53919), which derives from the Centers for Disease Control and Prevention's 2014 Behavioral Risk Factor Surveillance System survey\cite{BRFSS2014}. This dataset contains 253,680 respondent records and 21 predictor variables (including demographic and socioeconomic characteristics, health behaviors, healthcare access, self-reported health status, and medical history). The binary outcome, \texttt{Diabetes\_binary}, distinguished respondents reporting prediabetes or type 2 diabetes (Outcome = 1) from those in the dataset's no-diabetes category (Outcome = 0). The dataset contains 35,346 positive observations (14\%) and 218,334 negative observations (86\%). 

This experiment estimates a prevalence for an entire population, which is the quantity the established estimators are designed for and the quantity on which GAPCC makes no independent claim. Its purpose here is threefold: to confirm on real data that the anchoring step of eq.~\eqref{eq:global_shift} delivers the APCCv total exactly, to measure what that total inherits relative to APCC, and to verify two structural properties of the construction that the Methods derives but does not test.

We trained a gradient-boosted tree ensemble (XGBoost\cite{xgboost}, 200 trees of maximum depth four) without hyperparameter tuning or cross-validation. We partitioned the records into disjoint training, calibration, and evaluation pools, and within each replicate drew a training set of 5,000 records at the calibration prevalence, a calibration set of 10,000 records at the same prevalence, and an evaluation set of 16,000 records at a separate evaluation prevalence. Sampling was at the record level with the class prevalence fixed by design, so the class-conditional feature distributions are preserved and the shift between calibration and evaluation is purely a shift in the class prior. We crossed five calibration prevalences (0.05 to 0.30) with seven evaluation prevalences (0.01 to 0.50), giving 35 design cells, and ran 200 independent replicates in each, for 7,000 replicates with no failures. Four estimators were computed on the identical draw within each replicate, so all comparisons are paired: APCC, APCCv, GAPCC in its default anchored configuration, and GAPCC with the anchoring step disabled. GAPCC partitioned the score range into 11.1 bins on average (range 5 to 19).

\begin{figure}[htbp]
\centering
\includegraphics[width=\textwidth]{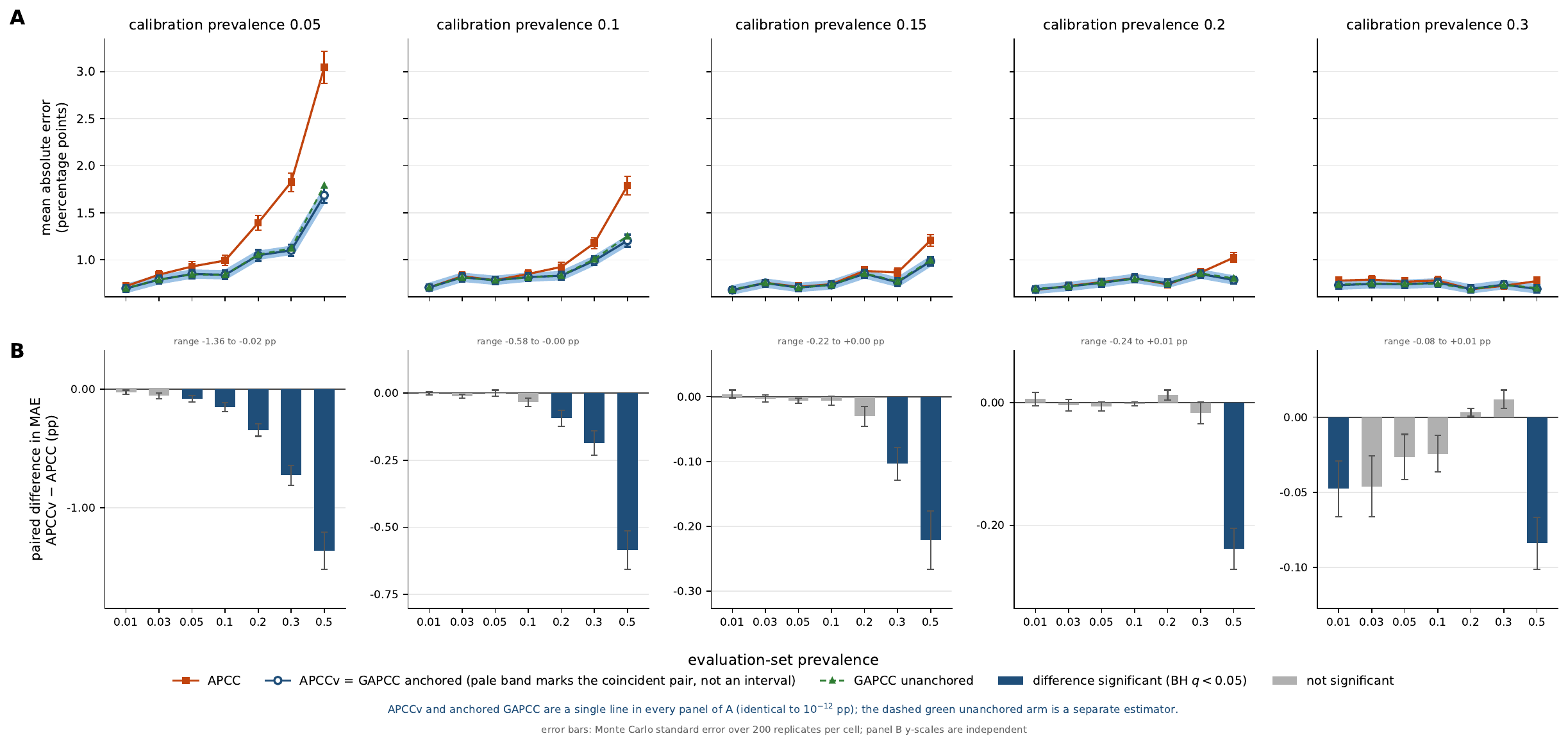}
\caption{Results for Experiment 2 on the CDC Diabetes Health Indicators
dataset. \textbf{(A)} Mean absolute error (MAE) of the prevalence estimate as a
function of evaluation-set prevalence, with one sub-panel per calibration
prevalence. APCCv and anchored GAPCC are a single line in every sub-panel: the
anchoring step of eq.~\eqref{eq:global_shift} makes them identical to
$10^{-12}$ percentage points, and the pale band marks this coincident pair
rather than an interval. The dashed green curve is GAPCC with anchoring
disabled, which is the only arm that can depart from APCCv. \textbf{(B)} The
paired within-replicate difference in MAE between APCCv and APCC; negative
values favor APCCv, and bars are shaded where the difference survives
Benjamini--Hochberg correction across all 35 cells at $q = 0.05$. The sub-panels carry independent vertical scales, annotated individually, because
the effect spans $-1.36$ to $-0.02$ percentage points across calibration
prevalences. Error bars are Monte Carlo standard errors over 200 replicates
per cell.}\label{fig:cdc}
\end{figure}

The anchoring identity held exactly. Across all 7,000 replicates the largest discrepancy between the anchored GAPCC total and the APCCv total was $1 \times 10^{-12}$ percentage points, which is numerical solver tolerance rather than a statistical difference. Anchored GAPCC does not compete with APCCv on a population total; it reproduces it. Any accuracy that GAPCC exhibits on the population prevalence is accuracy inherited from APCCv, and the contribution of the per-item construction appears only on subsets, as Experiment 3 demonstrates.

What the population total does inherit is substantial. Pooled over all 35 cells, mean absolute error was 0.959 percentage points for APCC and 0.831 for APCCv and anchored GAPCC alike, a paired reduction of 0.128 percentage points that favored APCCv in 30 of the 35 cells (Wilcoxon signed-rank $p = 2 \times 10^{-52}$; 13 cells individually significant after Benjamini--Hochberg correction \cite{Benjamini1995} at $q = 0.05$, all 13 favoring APCCv). The advantage is governed by the magnitude of the prior shift rather than by the evaluation prevalence alone: the per-cell advantage correlates with the ratio of evaluation to calibration prevalence at $r = 0.96$. Averaged across calibration prevalences, the reduction in MAE grows monotonically with evaluation prevalence, from 1.7\% at an evaluation prevalence of 0.01 to 31.7\% at 0.50. In the most shifted cell examined, a calibration prevalence of 0.05 evaluated at 0.50, APCC reached 3.05 percentage points of error against 1.69 for APCCv. This reproduces on real data the variance-minimizing property that Tasche establishes for APCCv within the ratio family \cite{Tasche2019}, and it is the reason our algorithm adopts APCCv rather than APCC as its default global estimator.

We can determine the contributions from the anchoring step by comparing to the unanchored algorithm.  Unanchored GAPCC, on average, is slightly worse: 0.838 against 0.831 percentage points, with the anchored configuration better in 26 of 35 cells (Wilcoxon signed-rank $p = 8 \times 10^{-10}$). The penalty is small in absolute terms and concentrated where the shift is largest, reaching 0.106 percentage points at a calibration prevalence of 0.05 evaluated at 0.50. Since anchoring is what makes the subset estimates of Experiment 3 sum to the population estimate, there is no accuracy argument for omitting it.

The degraded performance at low deployment prevalence is partly a structural issue for ratio estimators in general. The APCC point estimate is a ratio that is not constrained to $[0,1]$, and can return a negative value with appreciable frequency. Across this experiment, 169 of 7,000 APCC replicates produced a negative estimate, all of them at evaluation prevalences at or below 0.03 and 167 of them at 0.01, where the rate was 16.7\%. APCCv is not immune, returning a negative estimate in 151 replicates and at a rate of 14.9\% at an evaluation prevalence of 0.01; the instability is a property of the ratio form that both estimators share, not of APCC alone. Every practical implementation clips such estimates to zero, and clipping does bound the error of the individual estimate: at an evaluation prevalence of 0.01 it improved APCC's MAE from 0.803 to 0.712 percentage points. But it is a biased operation, and it concentrates probability mass at the boundary in exactly the regime where the quantity of interest is small. GAPCC constructs its estimate as a sum of model-adjusted probabilities, each of which lies in $[0,1]$ by construction, so no clipping is required of it. We verified this rather than assuming it: across 112 million per-item estimates, in both the anchored and the unanchored configuration, not one fell outside $[0,1]$, and every replicate returned finite values. The corresponding guarantee for the population estimate follows, since a sum of quantities in $[0,1]$ over $N$ items cannot leave $[0, N]$.

\subsection*{Experiment 3: Risk-stratified counts in a rural population}

\begin{figure}[htbp]
\centering
\includegraphics[width=\textwidth]{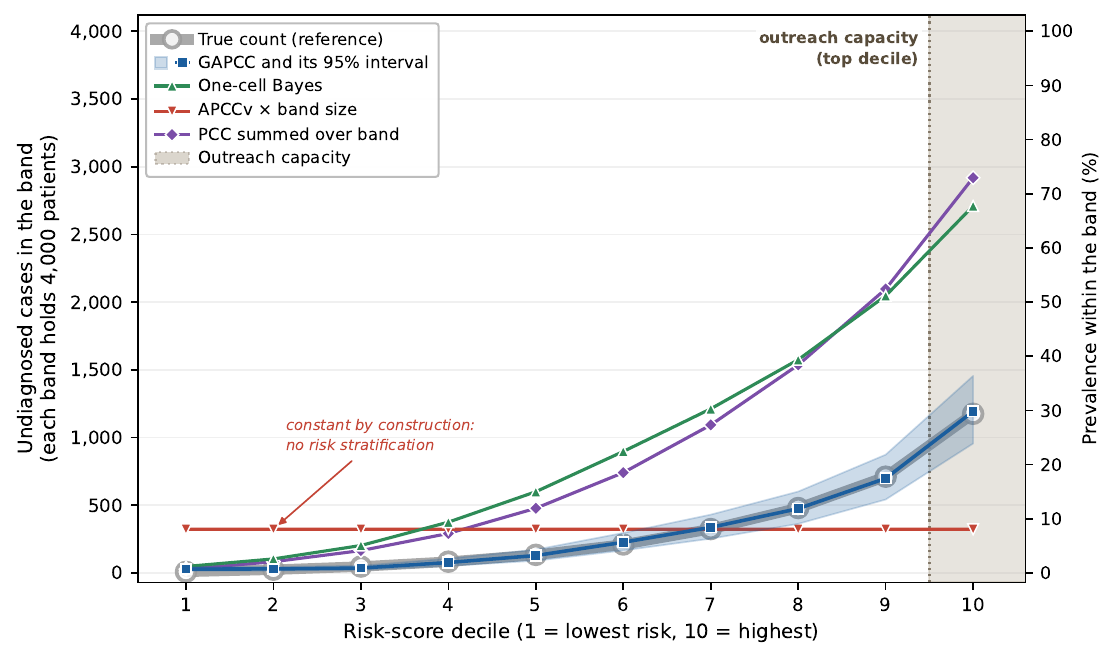}
\caption{A diabetes risk model developed at a tertiary referral clinic (30\%
prevalence) is applied to a rural population with 40,000 patients (8\%
prevalence, 3,200 true cases). Planning care for the highest-risk patients
requires an estimate of how many of them there are. Summing raw model probabilities within a decile, as probabilistic
classify and count does, greatly overestimates this number; distributing the
APCCv population estimate across deciles in proportion to their size greatly
underestimates it. GAPCC provides accurate count estimates at all
deciles. Summed over the ten deciles, the GAPCC counts equal the APCCv
population estimate exactly. Markers are means over 200 replicates; the shaded
band is the mean GAPCC 95\% interval. Interval coverage is close to nominal in
the upper deciles and degrades in the lowest deciles, where the expected count
is small; see text.}\label{fig:ruralpanel}
\end{figure}

Experiments 1 and 2 estimate a count for an entire population. In experiment 3, we turn our attention to evaluating our method on interval-defined subsets of the data. We simulated a diabetes risk model developed at a tertiary referral center and deployed to a rural population (Figure~\ref{fig:ruralpanel})-- a setting in which the deployment prevalence is far below the development prevalence and the resources required depend on the count within the highest-risk patients rather than on the panel-wide total. In other words, we want to assess how our estimates perform when partitioning our population into high, medium, or low risk individuals--a common real world example where prior probability shift arises.

The classifier was the same gradient-boosted ensemble used in Experiment 2, trained and calibrated on 10,000 patients drawn at 30\% diabetes prevalence, standing in for a referral population, and applied to a panel of 40,000 patients drawn at 8\% prevalence, giving 3,200 true cases and a 3.75-fold prior probability shift. Features and labels were drawn from the CDC Diabetes Health Indicators dataset used in Experiment 2, so the class conditional score distributions are preserved and the shift is purely in the class prior. Patients were ranked by model score and partitioned into ten equal deciles of 4,000 patients each. GAPCC estimated a count and a 95\% interval for each decile. We compared three baselines: the sum of raw model probabilities within each decile (PCC applied to the subset), a single-cell Bayes estimate that applies the deployment prevalence to each decile through the classifier's confusion matrix, and the APCCv population prevalence multiplied by the decile size, which is the only subgroup estimate a population-level method can supply. We ran 200 independent replicates, redrawing the training, calibration, and panel samples in each. GAPCC partitioned the score range into 12.4 bins on average.

In the targeted decile the true count averaged 1,176 cases, which is 36.7\% of
all cases in the panel, and GAPCC estimated 1,193 cases with a mean 95\%
interval of 956 to 1,455 and coverage of 96.5\%. The baselines failed in
opposite directions. Summing raw probabilities gave 2,918 cases, an
overestimate of 1,743, and the single-cell Bayes estimate gave 2,710, an
overestimate of 1,534; a program sized on either would plan for roughly two and
a half times the cases it could find. The APCCv population estimate
distributed across deciles gave 323 cases in every decile by construction,
underestimating the targeted decile by 852 cases. This is unsurprising, since a population-level
prevalence carries no information about where in the score distribution the
cases lie. Root mean squared error in the targeted decile was 113 cases for
GAPCC against 1,743, 1,535, and 853 for the three baselines, a reduction of
7.6-fold to 15.4-fold. For the remaining 90\% of the panel, which the program
would not contact, the true count averaged 2,024 cases and GAPCC estimated
2,040 with an interval of 1,599 to 2,534.

Interval coverage was close to nominal where the expected count was moderate or
large and degraded where it was small. Pooled across deciles 6 through 10
coverage was 94.8\%, and each of those five deciles individually fell between
93.0\% and 96.5\%. Pooled across deciles 1 through 5 coverage was 63.3\%, and in
the lowest decile, where the true count averaged 8.6 cases, coverage was 17.5\%.
This is because GAPCC carries a small positive bias of roughly 10 to 20
cases which is comparable to the entire content of the lowest decile, while the interval shrinks faster than the bias; 164 of the 165 misses in that decile fell below the lower bound. Yet despite this degradation, GAPCC point estimates were accurate across the full risk range, in the low-risk deciles as
well as the high-risk ones, and were the most accurate of the four methods in
eight of the ten deciles. The two exceptions are the lowest decile, where
summing raw probabilities was better by 0.3 cases against a true count of 9,
and the seventh, where the global prevalence coincides with the local prevalence. With this, we recommend ommitting the interval estimates when the estimated counts is less than 100.

The variance decomposition identifies where the remaining uncertainty
originates. In the targeted decile 83.2\% of the interval variance is
attributable to the finite calibration sample, 11.8\% to estimation of the
population prevalence, and 5.0\% to binomial count noise. We also
compared the analytic interval with a percentile bootstrap of the same
estimator at 100 resamples over 90 replicates. The analytic interval was 11.0\%
narrower, 155 cases against 174, with comparable coverage, 94.4\% against
95.6\%, and was 100-fold faster to compute. The decomposition above is available
from the analytic form and is not produced by resampling.

\subsection*{Experiment 4: Covariate shift}

Experiments 1 through 3 hold the class-conditional score distributions fixed and
move only the class prior. Experiment 4 examines the opposite--we hold the prevalence fixed and instead change the feature distributions. More specifically, we mimic this ``covariate shift" by resampling our data in such a way that the $P(Y|x)$ remains fixed while $P(x|Y)$ does not. To do this we drew calibration and deployment sets from the CDC data at a common prevalence of 0.15, then resampled the deployment set from a held-out pool with probability proportional to $\exp(\tau\,\mathrm{logit}(s))$. The tilt parameter $\tau$ ranged over six nonzero values from $-0.15$ to $+0.30$ with $\tau = 0$ as a no-shift control, shifting the largest score-bin occupancy by 1.3\% at $\tau = 0$ and by 9.4\% at $\tau = 0.30$. The classifier was again the
gradient-boosted ensemble of Experiment 2. We ran 15 replicates at each of the
seven tilt levels, for 105 replicates with no failures.

\begin{figure}[htbp]
\centering
\includegraphics[width=0.92\textwidth]{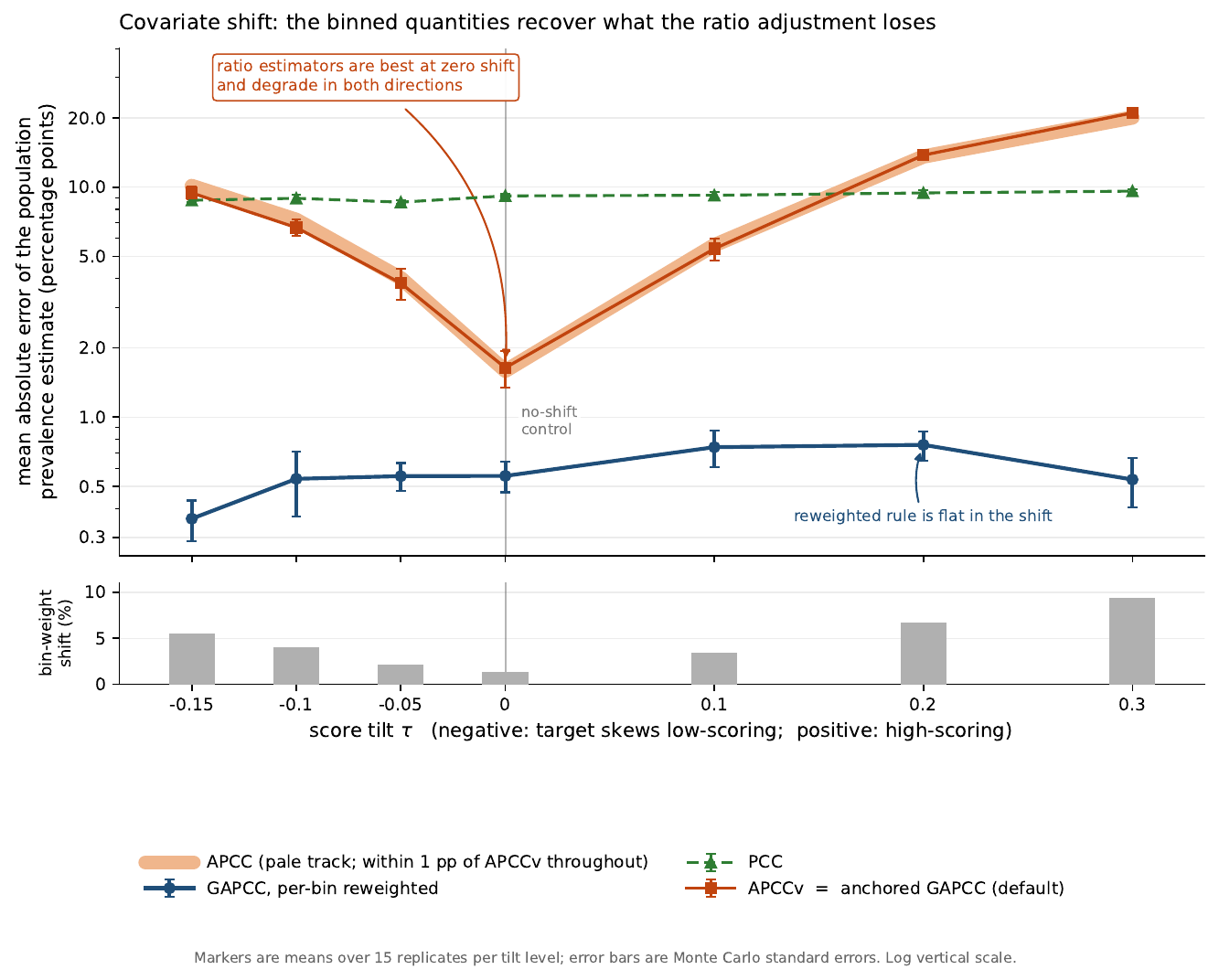}
\caption{Covariate shift on the CDC dataset, 105 replicates across seven tilt
levels. Mean absolute error of the population prevalence estimate as a function
of the score tilt $\tau$, which resamples the deployment set on the model score
alone and therefore moves the feature distribution while preserving
$P(Y = 1 \mid x)$. The vertical scale is logarithmic. The ratio estimators are
most accurate at zero shift and degrade in \emph{both} directions, reaching
9.4 percentage points when the target skews toward low scores and 21.0 when it
skews high; APCC tracks APCCv to within 1 percentage point at every level and
is drawn as a pale track rather than a separate curve. PCC is insensitive to
the tilt but uniformly poor, near 9 percentage points, because the classifier
is deliberately miscalibrated and PCC applies no correction. The per-bin
reweighted combining rule stays below 0.8 percentage
points throughout and shows no trend in the shift, using only calibration
labels and target-set scores. The lower strip gives the largest change in
score-bin occupancy between the calibration and deployment sets, confirming
that the induced shift is real and graded, from 1.3\% at the control to 9.4\%
at the largest tilt. Markers are means over 15 replicates per level; error bars
are per-level Monte Carlo standard errors, and are therefore narrower than the
pooled confidence intervals quoted in the text, which aggregate across tilt
levels whose means differ by design.}\label{fig:covshift}
\end{figure}

The adjusted estimators drastically degraded as the shift grew. (Figure~\ref{fig:covshift}). When pooled over the six nonzero tilt levels, mean absolute error on the population prevalence was 10.0 percentage
points for APCCv and hence for anchored GAPCC (95\% CI 8.7 to 11.3), 10.1 for
APCC, and 9.1 for PCC. The width reflects the spread of the shift
conditions rather than the precision at any one level; the per-level standard
errors plotted in Figure~\ref{fig:covshift} range from 0.30 to 0.66 percentage
points. 

Both ratio estimators attain their minimum at the no-shift control and worsen in either direction: APCC's error grew 12.6-fold and APCCv's 12.8-fold between the control and the largest positive tilt, from
1.6 and 1.6 percentage points to 20.1 and 21.0, and reached 10.1 and 9.4
percentage points at the largest negative tilt, where the target population
skews toward low scores rather than high. PCC was unchanged across the range at
1.05-fold, since it applies no correction for the shift to disturb.

Because GAPCC estimates a local prevalence $\alpha^{(k)}$ within each score bin on the
calibration set, and the bin occupancies $w^{(k)}$ of the target set are observable
without labels, the same stored quantities can be recombined as
\begin{equation}\label{eq:reweight}
\hat{\alpha}_{\text{reweighted}} = \sum_k w^{(k)}\, \alpha^{(k)}_{\text{cal}},\qquad  w^{(k)} = \frac{N^{(k)}_{\text{target}}}{N_{\text{target}}} 
\end{equation}

which reweights the calibration-measured local prevalences by the target
population's own distribution over the score range rather than rescaling a
single global quantity.

This estimator yields 0.58 percentage points of mean
absolute error pooled over the nonzero tilt levels (95\% CI 0.48 to 0.68), a
paired reduction of 9.44 percentage points against APCCv (95\% CI 8.12 to
10.76; Wilcoxon signed-rank $p = 2 \times 10^{-16}$) and of 8.52 against PCC
(95\% CI 8.28 to 8.75; $p = 2 \times 10^{-16}$). That is a 17-fold reduction
relative to APCCv and a 16-fold reduction relative to PCC, rising to 39-fold
against APCCv at the largest tilt, and unlike the adjusted estimators it did not
degrade with the magnitude of the shift (0.96-fold from the control to
$\tau = 0.30$; see the flat lower trace of Figure~\ref{fig:covshift}). Nothing in eq.~\eqref{eq:reweight} is privileged: the bin edges are the ones GAPCC estimated, $\alpha^{(k)}_{\text{cal}}$ uses only calibration labels, and $w^{(k)}$ uses only target scores.

Two qualifications bound this result. First, eq.~\eqref{eq:reweight} is not the
shipped default: the anchored configuration reported everywhere else in this
paper rescales to the APCCv total and therefore cannot benefit from it, and
selecting the reweighted rule is currently a manual choice rather than an
automatic one. Exposing that choice, ideally driven by a test for which shift
regime obtains, is the most immediate target for the next version of the
implementation. Second, this experiment is a demonstration at 15 replicates per
tilt level rather than a systematic study; the effect is large enough that the
confidence intervals above exclude any ambiguity about its direction, but we do
not characterize its dependence on the degree of miscalibration, the classifier
family, or the shape of the tilt.

The degradation of the ratio estimators under a violated assumption is itself
not a new observation. Ziegler and Czy\.z \cite{Ziegler2024} study a closely related situation,
introducing a second confusion matrix so that the unlabeled set violates the
weak prior-probability-shift assumption, and report that black-box-shift,
invariant-ratio, and Bayesian maximum \emph{a posteriori} estimates all
deteriorate once the discrepancy between the labeled and unlabeled
class-conditional prediction distributions grows large, while remaining
tolerable for small violations \cite{Ziegler2024}. Our tilt induces that
violation through the feature distribution rather than by construction, and
spans a range over which the deterioration is severe rather than tame. What the
binned representation adds is a remedy within the same framework: the local
prevalences estimated on the calibration set remain reusable under the shift
because the target bin occupancies are observable without labels, and the same
quantities support counts on score-defined subsets, which a posterior over a
global prevalence vector does not provide. What this experiment establishes is
therefore narrower and sufficient: the binned representation carries enough
information to address covariate shift as well as prior shift, within one
framework and without additional labels.

\section*{Discussion}
We developed a method for quantification estimates using binary data based on machine learning models and classical statistics. For binary problems, the output for each data point can be viewed as a single Bernoulli trial, and the number of successes in a series of such trials follows a Poisson-Binomial distribution. The mean of the Poisson-Binomial distribution is exactly the PCC estimate that has previously been referred to as a ``non-solution'' \cite{Forman2005} despite its statistical validity. However, when adjusting the PCC estimate for the model performance, as we did here, with GAPCC or with the similar APCC method, the issues raised in \cite{Forman2005} are no longer present, since the procedures are generalizable to arbitrary class imbalances.

The experiments above establish the utility of GAPCC. Experiment 1 demonstrates that GAPCC works in a idealized setting with synthetic data, and replicates the accuracy of APCC, as GAPCC was designed to do by construction). Experiment 2, using a real CDC diabetes dataset, demonstrates a substantial accuracy advantage relative to APCC under large prevalence shift. Together these experiments demonstrate that GAPCC is safe to adopt by default; it generally equals or outperforms APCC. Experiment 3, extrapolating the CDC diabetes dataset to a theoretical rural health use case, demonstrates one of the major innovations of GAPCC: count estimations within score-defined subgroups that a population-level prevalence approach such as APCCv cannot distinguish at all. Experiment 4 demonstrates that GAPCC’s per-bin count estimations can be recombined to handle covariate shift, a regime in which every ratio estimator in the comparison, including GAPCC’s own default anchored configuration, degrades by an order of magnitude. Together—or in some cases, separately—these innovations have the potential for substantial impact across many real-world counting and prevalence-estimation problems.

We tested our method against the classify-and-count family of quantification
methods. In Experiment 2, GAPCC reduced mean absolute error relative to APCC in
30 of the 35 design cells, with the advantage concentrated where the prior shift
was largest. In the remaining five cells APCC was nominally better, by between
0.003 and 0.012 percentage points; none of those five differences survived
Benjamini--Hochberg correction, and they occur where the shift is smallest, four
of them at a ratio of evaluation to calibration prevalence between 0.67 and 1. 

Our interpolation procedure also lends itself to subsampling and bootstrapping in a way APCC does not, because an APCC prevalence estimate computed on a subsample can be negative whenever the
probabilistic classify-and-count estimate falls below the false positive rate
measured on the test set. Averaging over subsamples is therefore available to
GAPCC as a variance-reduction device, and this is what allows usable estimates
to be recovered even from a weakly discriminating model. In summary, GAPCC is safe to adopt by default; it generally equals or outperforms APCC.

GAPCC cannot produce negative count estimates, as is possible for both APCC and
APCCv. For example, as comparators in Experiment 2, APCC and APCCv returned a negative value in 169 and 151 of 7,000 replicates respectively, concentrated entirely at the lowest evaluation prevalences. Most implementations of such algorithms clip these estimates to zero. For some situations, particularly when the estimate has very high variance, clipping can make the ratio estimate more accurate than it would otherwise be, but any such gain comes from introduction of arbitrary bias, not on an increase in information. GAPCC does not clip; no GAPCC estimates fall outside $[0,1]$. Two other routes to a bounded estimate exist. Vaz and colleagues
define a restricted invariant-ratio estimator by projecting the unrestricted solution onto the probability simplex \cite{Vaz2019}, and Ziegler and Czy\.z
obtain estimates constrained to the simplex by placing the same estimator
family in a Bayesian model and reporting the posterior over the prevalence
vector\cite{Ziegler2024}. The distinction is that GAPCC's estimates are bounded
by the form of the estimator rather than by a correction applied afterward.

Among the confusion-matrix estimators, GAPCC alone acts directly on the
per-item model output, which is what permits intervals on counts within
score-defined subsets rather than on the population prevalence alone (see
eq.~\eqref{eq:poisbin-var} and the decomposition of
eq.~\eqref{eq:var_decomp}). Bayesian treatments of the same estimator family
supply credible intervals for the population prevalence
vector\cite{Ziegler2024} but do not address counts on arbitrary subsets of the
deployment set.

One potential albeit slightly unrealistic limitation occurs when the calibration data has very few instances of a class. GAPCC requires sufficient calibration data in \emph{each} class for every bin; insufficiency in the minority class impairs performance. In a factorial experiment varying calibration size, calibration prevalence, and evaluation prevalence, GAPCC was less precise than APCC under some conditions with fewer than 5{,}000 calibration negatives.  In the most extreme condition we examined (a balanced calibration set of 5{,}000 drawn from a population with 10\% training prevalence, evaluated at 50\% prevalence) GAPCC’s mean absolute error was twice as large as APCC’s. This is the fundamental operational design tradeoff for GAPCC: the more calibration bins it uses, the more refined its local prevalence correction can be; yet if the the number of bins is too high, there will be too few calibration samples to work with. Identifying the optimal number of bins and bin-boundary locations, ideally with a per-bin minimum-count criterion applied separately to each class, is a future direction for improving the GAPCC algorithm, particularly if it is deployed in situations that would be unusual for the real world.

Among the two count distributions that condition on the adjusted
probabilities, the Poisson is preferable to the Poisson-Binomial, since its
larger variance makes it the more conservative of the two. However, 
recommend the negative binomial carried on the full variance decomposition of
eq.~\eqref{eq:var_decomp}, which attained 92.5\% coverage in the same
experiment and is what our implementation uses by default. The distinction
matters for downstream tasks that consume the interval rather than the point
estimate, such as sizing recruitment for a clinical trial.

Both APCC and GAPCC require a set of distinct calibration cases from the cases used to train the classifier. There are a few situations in which these cases could be used to improve the classifier, followed by use of PCC, and get better estimates. These cases would include: (1) When there is no prevalence shift or when the shift is small relative to (G)APCC's noise; (2) When the model is strong and well-calibrated. A nearly perfect classifier has $\hat e_1 \to 1$, $\hat e_0 \to 0$, so (G)APCC's correction factor(s) approaches 1 and it converges to PCC, while still paying the cost of parameter estimation, and (3) When $n_{\text{cal}}$ is tiny. (G)APCC's denominator is a difference of two sample means. At tiny $n_{\text{cal}}$ these denominators can be near zero, giving wild estimates. 

One can generalize these methods to multiclass models, preferably via an one-vs-all classification, with appropriate normalizations to ensure the total population is fixed. Otherwise, one can simply replace the Poisson-Binomial and the Poisson models with the Poisson-Multinomial and Multivariate Poisson distribution. Such a generalization will require a careful re-derivation of our analytical confidence intervals, yielding both calibration and deployment variance corrections for each class

\section*{Methods}

This section proceeds in three parts. We first establish the count distribution
that follows from treating each model output as a Bernoulli trial, then
construct the GAPCC correction itself (the binning of the score
range, the local prevalence within each bin, and the anchoring of the total to
the APCCv estimate) and finally derive the variance decomposition
from which the subset intervals are built.

We are ultimately interested in the following question
\begin{question}
Given a sample of size $N$, how many ``events'' do we expect to see?
\end{question}
where an ``event'', broadly defined, is the occurrence of binary outcome of interest. These events might be immediately observable upon inspection (such as whether a box of cereal taken from a grocery store shelf weighs at least 450 grams) or may be latent, to be observed at some point in the future (such as development of cancer or diabetes, readmission to a hospital, voting for a particular candidate, or having an automobile accident).

At a high level, GAPCC solves this task in four steps. First, a classification model is selected. Second, a confusion matrix is tuned to yield optimal true positive and false positive rates for predictions. Third, prevalence in the new dataset is estimated by subsampling the test set and creating a class imbalance curve to be used for interpolation. Lastly, a final estimate of the count with probability distribution is constructed.

For simple and/or abstract problems, such as the likelihood of rolling particular numbers on dice, a classification model can be selected based on theory. However, most real-world problems (particularly those of sufficient importance and complexity to merit computer-aided solutions) will be best served by training a machine learning classification model on some set of features. Without loss of generality, we will assume such a model for further descriptive purposes here.

Let $\mathcal{D} \subset \mathcal{X}\times\mathcal{Y}$ be a data set with an arbitrary feature space $\mathcal{X}$ and a fixed, discrete label space $\mathcal{Y} \cong \{0,1\}$ denoting the binary outcome of interest. The data set is  partitioned into three subsets: $\mathcal{D} = \mathcal{D}_{train} \cup \mathcal{D}_{test} \cup \mathcal{D}_{val}$. Given an appropriately defined loss function (binary cross entropy), the result is a model that yields
\begin{equation}\label{eq:model_prob}
    p_i = P(Y=1| X=x_i)=f(x_i;\theta)
\end{equation}
where $f(x;\theta)$ is a (possibly discontinuous) function fixed by the model architecture with parameters $\theta$. The confusion matrix $P(Y_r|Y_p)$ or $P(Y_p|Y_r)$ is then constructed to assess the quality of the model.

We note that GAPCC can be further generalized to address situations in which the event probabilities are not independent, i.e., where
\begin{equation}\label{eq:model_prob_dependent}
    p_i = P(Y_i=1| X_1=x_1,...,X_n=x_n)=f(x_1,...,x_n;\theta)
\end{equation}
For example, in a series of blood pressure readings from the same individual, each reading will depend somewhat on the previous reading. Such situations are often amenable to approximation\cite{Chen1975}. However, we assume the independence of the event probabilities for the presentation here.

An individual result can be interpreted as a single Bernoulli trial, and  the model output on the entire data set represents a series of $N$ Bernoulli trials. The number of events will then be described by the Poisson-Binomial distribution:
\begin{equation}\label{eq:poiss-binom}
P(K=k) = \sum_{A\in F_k}\prod_{i\in A}p_i\prod_{j\in A^C}(1-p_j)
\end{equation}
where $F_k$ is the set of all subsets of $k$ integers. The mean and variance of eq.~\eqref{eq:poiss-binom} are
\begin{align}
 \mathbb{E}[K] &=\sum_{i=1}^N p_i   \label{eq:poisbin-mean}\\
 \text{Var}[K] & = \sum_{i=1}^N p_i(1-p_i) \label{eq:poisbin-var}.
\end{align}
This formulation of allows us to not only estimate the number of events we expect, but also the variation in this estimate.  Note that eq.~\eqref{eq:poisbin-mean} is also the PCC estimate\cite{Bella2010}. However, imperfect model performance introduces biases that need to be controlled for via the confusion matrix, as we will show in the following subsection.

Under certain circumstances the Poisson-Binomial model can instead be approximated by Poisson distribution with the same mean. These circumstances are formalized in Le Cam's theorem \cite{LeCam1960} and can be thought of as a generalization of the law of rare events. Application of Le Cam's theorem is particularly useful for cohorts in which the probability of transitioning is small and/or the estimated number of events is large.

\subsection*{Generalized Adjusted Probabilistic Classify and Count (GAPCC)}\label{sec:gapcc}

The theory presented above is only applicable if we have a set of probabilities $p_i\equiv P(Y = 1| x_i)$ that accurately reflect reality, which is often not the case in machine learning. In fact, a large body of literature on \textit{calibration} (see \cite{SilvaFilho2023} for a recent survey of the field) has sought to remedy this via algorithms such as isotonic regression \cite{barlow1972isotonic} and Platt scaling \cite{Platt1999ProbabilisticOutputs}, whose relative behavior across classifier families has been characterized empirically \cite{NiculescuMizil2005}. These methods work well when the trained model is deployed on unseen data with the same underlying global prevalence but give biased estimates if this new prevalence differs. This change in prevalence, also known as \textit{prior probability shift} \cite{Saerens2002}, can be accounted for using Bayesian inference \cite{Ziegler2024}, expectation-maximization \cite{Saerens2002}, or optimizing some objective function like the variance of the estimate such as the APCCv \cite{Tasche2019}. Oftentimes these methods call for already calibrated probabilities. Here we present a hybrid algorithm which combines the best of all three of these approaches to construct an estimator for calibrated probabilities which are robust under prior prevalence shifts, allowing for unbiased inference of eqs.~\eqref{eq:poisbin-mean} and \eqref{eq:poisbin-var} and downstream modeling of count distributions.  Our method also provides analytical confidence intervals with competitive coverage to bootstrap based approaches.

Without belaboring all of the technical details, our approach takes the raw model probabilities $p_i$, bins them, estimates the local prevalence in each bin as a function of the global prevalence of the data, and constructs a local row-normalized confusion matrix in each bin. When applied to a new dataset with unknown prevalence, we first estimate the global prevalence using established methods such as the APCC or APCCv, then we use this estimate to find the prevalence present in each bin. We then combine these with the row-normalized confusion matrix to construct an appropriate column-normalized confusion matrix, and multiply the result by the raw output probabilities to get our calibrated probabilities. We will now explore this procedure in more detail. 

\subsubsection*{Constructing the confusion matrices}

Let $Y_r$ and $Y_p$ be random variables which denote the real label of a sample and the predicted label of the sample under some threshold-based decision rule. Let $N_{r=1}$ and $N_{p=1}$  denote the number of patients with $Y_r=1$ and $Y_p=1$ and similarly for $Y_i=0$.  As is standard in the statistics literature, we will use a hat (e.g. $\hat{ N_i}$) to denote the estimate of the quantity of interest.

A confusion matrix for any classification algorithm is an array of counts denoting the correctly and incorrectly classified samples in a dataset. Conventionally, this requires picking a threshold $t$ and classifying everything above $t$  as belonging to class 1, and the rest to class 0. One can then normalize the confusion matrix by either the row sums or column sums to obtain the following conditional probability distributions: 
\begin{align*}
P(Y_p | Y_r) & : \text{row-normalized} \\ 
P(Y_r|Y_p) & : \text{column-normalized}.
\end{align*}
The correspondence between the normalized confusion matrices and conditional probability distributions is the basis for most of the confusion-matrix and Bayesian based approach for dealing with prior probability shift.  Moreover, the row-normalized form of the confusion matrix is invariant under such shifts \cite{Luque2019}, and is often used as a starting point. The APCCv estimate \cite{Tasche2019} uses these facts, along with the ``soft'' prevalence estimate (equivalent to eq.~\eqref{eq:poisbin-mean}), to derive the estimate.

Our goal, which differs from the APCC and its cousins, is to utilize the column-normalized version of the confusion matrix to obtain our calibrated probabilities:

\begin{equation}\label{eq:model_adj_probability}
Q(Y_r=1 | x_i) =\sum_{Y_p\in \{0,1\}} P_t(Y_r=1|Y_p) P(Y_p |x_i).
\end{equation}
This may seem like an odd choice, given that fact that the row-normalized matrices are invariant, and the column-normalized matrices are not. However, the column-normalized version offers one distinctive advantage: it can be interpreted as an $L_1$-rotation. Consider some model output $P(Y|x_i) = (p_i, 1-p_i)$  which is meant to estimate some true underlying probability $Q(Y|x_i) = (q_i, 1-q_i)$. Since both $P$ and $Q$  are probabilities, they are constrained to live on an $L_1$ -sphere, and so are connected by an $L_1$-rotation. In reality, there is a different rotation for each given probability, and one global transformation may not be sufficient to perfectly calibrate the output. In other words, we want something akin to $ P_t(Y_r=1|Y_p, x_i)$. \, where each point gets its own ``confusion matrix'' which acts as this unique $L_1$-rotation. In reality, however it is not that simple, but we make the mild assumption that points that are close together in the feature space $\mathcal{X}$ have similar risk probability. In more technical language, the proposed map is Lipschitz continuous. However, we know that  $P(Y|x_i)$ is a measurable function between $\mathcal{X}$ and the interval $[0,1]$, with respect to their appropriately defined $\sigma$-algebras, and so maps partitions of $[0,1]$ onto a partition of $\mc{X}$. Under this assumption, we can then argue that confusion matrices defined via a partition of $[0,1]$ can behave somewhat similarly to those defined on a partition of $\mathcal{X}$. However, if we want these partitions to be sufficiently small such that it mimics a small neighborhood of a point about $x_i$, then we need Lipschitz continuity.

Ignoring prior shift for the time being, we also need a principled way to pick the threshold for the confusion matrix. For this, we choose a procedure where we use eq.~\eqref{eq:model_adj_probability} to construct our estimate Poisson-Binomial estimate eq.~\eqref{eq:poisbin-mean} on the test set as a whole: 
\begin{equation} \label{eq:min}
    t^* = \underset{t}{\text{argmin}} \left( | \mc{D}^1_{test} | - \sum_{x \in \mc{D}_{test}}\sum_{Y_p\in \{0,1\}} P_t(Y_r=1|Y_p) P(Y_p |x) \right) ^2.
\end{equation}
Stated another way, this is equivalent to is equivalent to finding a threshold $t^*$ such that
\begin{equation}\label{eq:tune_result}
\sum_i \bm{1}\{p_i \ge t^*\} = \sum_i p_i = \hat{N}_{p=1}.
\end{equation}
That is, we tune until the CC and the PCC estimate on the test set are equivalent. Functionally, this allows us to replace all occurrences of the CC estimate with the PCC estimate in downstream applications.

\subsubsection*{Finding the bins}
The threshold in eq.~\eqref{eq:min} can also be used to find our bins by promoting the single-bin minimization to a binary segmentation algorithm. After we find eq.~\eqref{eq:min} on the entirety of the data, we take the samples on either side of the threshold and find eq.~\eqref{eq:min} on both sides, separately. Once the new threshold on both sides is found, we do it again on either side of those thresholds and so on until a stopping criterion is met.

At each split we perform a likelihood ratio test based on a simple binomial model with or without the threshold present. If the difference in the binomial likelihood of having the split and not having the split is larger than some threshold obtain by an appropriate null model, then the split is accepted, otherwise the recursion terminates.  Our null model takes each candidate segment, and permutes the true labels of the data inside. It then retunes the threshold, and finds the likelihood ratio at that proposed split point. It does this for many permutations, building a null distribution of the likelihood ratios. We then terminate if the associated p-value of the likelihood ratio is $\ge .05$, or some other specified level.

This procedure yields bins that are near-homogeneous. It also tends to yield large bins at the tails of the distribution near 0 or 1, especially for models where the class separation is easy to distinguish. These large bins can still carry residual bias due to inhomogeneity in the distribution of $Y_r$ \textit{within} the bin. For example, if a bin spans from 0 to .15, one can reasonably expect fewer samples of class 1 near probability  0 compared to probability .15, despite the fact that the bin \textit{on the whole} can be modeled as homogeneous. This can increase bias when sampling from these bins, or from intervals which substantially overlap these bins. To further reduce this bias we partition these extremal bins using the quantiles of the minority class distribution in the bin (i.e. positive class near 0, and negative class near 1). This ensures that each of these subbins has approximately the same number of the minority class, plus an extra edge bin with as few of the minority class as possible. In our final algorithm, this step is optional, but we recommend users use it to reduce the bias as much as possible. Once the bins have been found we again apply eq.~\eqref{eq:min} within each bin, and construct our local row-normalized confusion matrices.

\subsubsection*{From global to local prevalence}
When the bins have been found, the next step is to find the local prevalence in each bin as a function of the global prevalence of the entire data set. This relies on three quantities: the global prevalence as well as the fraction of positives and negatives samples that fall within the bin. Denote these fractions by $\pi^{(k)}_1$ and $\pi^{(k)}_0$, and let $\alpha$ be our global prevalence of the entire data. Then, the local prevalence in each bin is given by the

\begin{equation}\label{eq:local_prev}
    \alpha^{(k)} = \frac{\alpha \pi_1^{(k)}}{\alpha \pi_1^{(k)} + (1-\alpha)\pi_0^{(k)}}.
\end{equation}
The numerator can be interpreted as the probability that one draws a single sample with $Y_r=1$ (the $\alpha$ term) times the probability that a given sample with $Y_r = 1$ falls within the given bin. The denominator, by the same logic, yields the total number of the samples found within that bin. This follows from Bayes' rule.

The parameters $\pi^{(k)}_1$ and $\pi^{(k)}_0$ are found on the calibration set, but are themselves invariant under prior shift. This allows us to find these quantities when calibrating the model, and utilize them for deployment without worry, so long as we are working under the assumption that prior shift alone accounts for the differences in observed prevalence. This is, as discussed above, the main assumption of both our proposed method, and the methods we compare against. This means that when we deploy our model on a new dataset, we only need to estimate the global prevalence of the data. Our algorithm uses the APCCv estimator for the global prevalence, since it attains the minimum variance within the ratio family of estimators\cite{Tasche2019}. This will be important when we discuss our analytic confidence intervals: having a minimal variance means we generally obtain tighter confidence intervals.  We also include support for the APCC estimator, although it is recommended only for experimental use.

 \subsubsection*{Local shifts: mimicking hard and soft equivalence}
Central to our algorithm is eq.\eqref{eq:min} and its corollary eq.\eqref{eq:tune_result}. This allows us to use the soft and hard (i.e. CC and PCC) estimates interchangeably in our calculations. Upon deployment, where we do not know the correct class assignments, such an assertion is not necessarily true. To rectify this, we want to mimic this hard-soft equivalence without any knowledge of true class labels. We do this by applying a logit-shift to all the probabilities within a given bin so that the two sums match. Specifically, we solve the following equation
 \begin{equation}
 \sum_{i\in \text{bin k}} \bm{1}\{p_i \ge t^*_{(k)}\} = \sum_i \text{expit}\left( \text{logit}(p_i ) + \delta^{(k)}\right)
 \end{equation}
 to obtain a set of shifted probabilities $S(Y_p = 1 | x_i,k) \equiv s_i \equiv \text{expit}\left( \text{logit}(p_i )+ \delta^{(k)}\right)$ within each bin. We solve this using Brent's method.

 \subsubsection*{Local column-normalized confusion matrices}

We can now construct our local matrices. Consider a data set with $N^{(k)}$ samples in bin $k$ with raw outputs model outputs $p_i^{(k)}$.  The local column-normalized confusion matrix is then given by 
\begin{equation}\label{eq:new_conf_mat}
P_{t^*_{k}}(Y_r | Y_p, k)= \left(\begin{array}{cc}
   \frac{\lambda ^{(k)}\alpha^{(k)}}{\lambda^{(k)} \alpha^{(k)} + \left(1 - \mu^{(k)} \right) \left(1-\alpha^{(k)} \right)} &    \frac{\left(1 - \lambda^{(k)}\right) \alpha^{(k)}}{\left(1 - \lambda^{(k)}\right) \alpha^{(k)} + \mu^{(k)}  \left(1-\alpha^{(k)} \right)}  \\
      \frac{\left(1 - \mu^{(k)} \right) \left(1-\alpha^{(k)}\right)}{\lambda^{(k)} \alpha^{(k)} + \left(1 - \mu^{(k)} \right) \left(1-\alpha^{(k)} \right)} &  \frac{\mu^{(k)}  \left(1-\alpha^{(k)} \right)}{\left(1 - \lambda^{(k)}\right) \alpha^{(k)} + \mu^{(k)}  \left(1-\alpha^{(k)} \right)}
\end{array}
\right)
\end{equation}
where $\lambda^{(k)}$ and $\mu^{(k)}$ are the true positive and the true negative rates of the model for bin $k$, calculated on the calibration data. We then apply this to our \textit{shifted} probabilities $S(Y_r|x_i)$ to obtain 
\begin{equation}\label{eq:final_probs}
Q(Y_r =1 | x_i, k) = \sum_{Y_p \in \{0,1\}} P_{t^*_{k}}(Y_r =1 | Y_p, k)S(Y_p |x_i,k).
\end{equation}
\subsubsection*{Anchoring the total estimate}
Before going any further we must reckon with one fact: some of the published algorithms are near optimal, and so improving upon them is a very difficult task. Specifically, as discussed before, the APCCv algorithm is the minimum variance estimator within the ratio family of ACC type estimators (a family of estimators that happens to contain the most efficient estimator) \cite{Tasche2019}. Instead of improving upon APCCv's estimate on the entire set, we anchor our soft total using our $q_i$'s to obtain to the APCCv estimate. Our contribution, therefore, is generalizing this APCCv estimate (hence the name GAPCC) to obtain individualized probabilities that perform better on subsets of the data. Our experiments show that this anchoring drastically improves our subset estimates relative to the unanchored estimates. So, the final step is to apply a global logit shift to match the APCCv estimate on the entire set by solving 

\begin{equation}\label{eq:global_shift}
N\alpha_{apccv} = \sum_k \sum_{i\in (k)} \text{expit}\left( \text{logit}(Q(Y_r = 1 |x_i, k)) + \Delta\right)
\end{equation}
for $\Delta$ using Brent's method. Here we let $i\in (k)$ denote the sum over bin $k$. We then have our final probabilities:

\begin{equation}\label{eq:final_est_real}
q_i^{(k)} \equiv \text{expit}\left( \text{logit}(Q(Y_r = 1 |x_i, k) + \Delta)\right).
\end{equation}
Anchoring in this way has the added benefit of reducing the variance of our estimate on subsets, as we will now discuss.  

\subsubsection*{Variance decomposition}

There are three independent sources of variance for our estimate. There is the variance coming from our count model, variance in our global estimator on the deployment dataset, and the variance due to the calibration dataset. For our purposes, we treat the bin edges,and the corresponding thresholds as fixed quantities. This also fixes the bin-specific shifts, since they depend only on the bins and the thresholds. Our empirical coverage suggests that these are reasonable assumptions, but including them may improve coverage in low-scoring regions.  We drop the bin superscript $k$ in what follows.

Consider first the unanchored estimate of $Q(Y_r = 1 | x_i)\equiv q_i$. Plugging in eq.\eqref{eq:new_conf_mat} to \eqref{eq:final_probs} gives
\begin{equation}
q_i\left(\alpha, \lambda, \mu\right) =  \frac{\lambda \alpha}{\lambda \alpha + \left(1 - \mu \right) \left(1-\alpha \right)} s_i + \frac{\left(1 - \lambda\right) \alpha}{\left(1 - \lambda\right) \alpha + \mu  \left(1-\alpha \right)}\left( 1-s_i \right).
\end{equation}
 Plugging in eq.~\eqref{eq:local_prev} further simplifies things. To see this, note that $\lambda$ and $\mu$ are the parameters of the row-normalized confusion matrix, i.e. counts $C_{rp}$  of the real labels $r$ that are predicted to be $p$ based on the local threshold, divided by $N_1^{(k)}=\pi_1^{(k)}\cdot N_1$ and $N_0^{(k)}=\pi_0^{(k)}\cdot N_0$ respectively. These will cancel the corresponding terms in eq.~\eqref{eq:local_prev} when the two are multiplied together. After a bit of algebra, we obtain 
 \begin{equation}
     q_i\left(\alpha_{apccv}, c_{11}, c_{00}, c_{0,1}, c_{10}\right) =  \frac{c_{11}\alpha_{apccv}}{c_{11}\alpha_{apccv} + c_{01} \left(1-\alpha_{apccv} \right)} s_i + \frac{c_{10}\alpha_{apccv}}{c_{10} \alpha_{apccv} + c_{00} \left(1-\alpha_{apccv} \right)}\left( 1-s_i \right).
 \end{equation}
 where we define $c_{rp} = C_{rp}/N_r$ with $N_r$ the total number of class $r$  in the dataset, but the $C_{rp}$ left bin-specific.

 Further, we note that the APCCv estimate also depends on auxiliary parameters $\bar{h}$, $e_0$ and $e_1$ (defined in \cite{Tasche2019}) as follows:
 \begin{equation}
 \alpha_{apccv} = \frac{\bar{h} - e_0}{e_1-e_0}.
 \end{equation}
This leaves the following sources of variation: $\bar{h},e_1,e_0, c_{11}, c_{10}, c_{01}, c_{00} $ plus the variance from the count distribution itself. To find the total variation of our individual estimates $q_i$, we then utilize the delta method:
\begin{align}\label{eq:delta_meth}
\delta q_i  &= \frac{\partial q_i}{\partial \alpha_{apccv}}\frac{\partial \alpha_{apccv}}{\partial \bar{h}}\delta\bar{h} + \frac{\partial q_i}{\partial \alpha_{apccv}}\frac{\partial \alpha_{apccv}}{\partial e_1} \delta e_1 + \frac{\partial q_i}{\partial \alpha_{apccv}}\frac{\partial \alpha_{apccv}}{\partial e_0}\delta e_0 
 + \sum_ {r = 0}^1\sum_{p = 0}^1\frac{\partial q_i}{\partial c_{rp}}\delta c_{rp}.
\end{align}
For ease of notation, we leave implicit the fact that we are holding other parameters constant when taking partial derivatives. For a given subset $S$, the variation in the total estimate is:
\begin{equation}
\delta\hat{N}_S = \sum_{i\in S} \delta q_i
\end{equation}
which leads to a variance of the form 
\begin{equation}\label{eq:tot_variance}
\mathbb{E}\left[\delta \hat{N}_S^2\right] = \sum_{i\in S} q_i(1-q_i) + \mathbb{E} \left[ \sum_{i\in S}\sum_{j \in S}\delta q_i\delta q_j \right].
\end{equation}
with the expectation taken over the joint distribution of the calibration and deployment datasets and the first term is the contribution from our Poisson-Binomial model. This decomposes into a variance associated with the deployment set, the calibration set, and underlying statistical model. The variation in parameters $e_0, e_1, c_{rp}$ are due the calibration, while the variation in  $\bar{h}$ is due to the deployment data. Since these two datasets are independent, the covariance between them is zero. We can then peel off the component associated with $\bar{h}$. The deployment variance is therefore
\begin{equation}
V_{\text{deploy}} =  \left( \sum_{i\in S} \frac{\partial q_i}{\partial \alpha_{apccv}}\frac{\partial \alpha_{apccv}}{\partial \bar{h}}\right)^2\mathbb{E}\left[ {\delta\bar{h}^2}\right].
\end{equation}
All of the cross terms, therefore, come from the calibration dataset. To simplify things further, we note that the positive and negative samples are independent and the covariance matrix reduces to a block diagonal form.  To make things simpler, we let $g_{i, \theta}$  denote the gradients of the $q_i$ with respect to the parameter $\theta $. Then, the structure of the covariance for the positive block is 
\begin{align}
    V_{\text{cal, 1}} &= \paren{\sum_{i\in S}g_{i,e_1}}^2 \expval{\delta e_1^2} +\paren{\sum_{i\in S}g_{i,c_{10}}}^2 \expval{\delta c_{10}^2} +  \paren{\sum_{i\in S}g_{i,c_{11}}}^2 \expval{\delta c_{11}^2} \nonumber \\  
    & +  2 \paren{\sum_{i\in S}g_{i,c_{10}}} \paren{\sum_{i\in S}g_{i,c_{11}}} \expval{\delta c_{10} \delta c_{11}} + 2\sum_{p = 0}^1 \paren{\sum_{i\in S}g_{i,e_1}} \paren{\sum_{i\in S}g_{i,c_{1p}}} \expval{\delta e_1 \delta c_{1p}}.
\end{align}
The negative block is identical with $1\leftrightarrow 0$. The explicit gradients are given in the Appendix, and all expectation values are taken with respect to the calibration data.

When the algebra is settled, the total variance can be decomposed as 
\begin{equation} \label{eq:var_decomp}
    V_S = V_{\text{alea}} + V_{\text{deploy}} + V_{\text{cal},1} + V_{\text{cal},0}
\end{equation}
where $V_{\text{alea}} = \sum_{i\in S} q_i\paren{1-q_i}$ is our Poisson-Binomial variance. 

\subsubsection*{Anchoring the total}
The above derivations for the variances are built on the unanchored total. Anchoring introduces an additional parameter $\Delta $ that must be accounted for and, moreover, induces dependence between the subset variances and the variance of the entire data set. By eq.~\eqref{eq:final_est_real}, the total estimate is given by 
\begin{align}
    N \alpha_{apccv} &= \sum_i \text{expit}\paren{\text{logit}\paren{q_{i\emptyset}}+\Delta} \\
    & = \sum_i G\paren {q_{i\emptyset}, \Delta}
\end{align}
where, in another abuse of notation, $q_{i\emptyset}$ is the unanchored probabilities. By the implicit function theorem, the variation in $\Delta$ can be written as 
\begin{equation}\label{eq:implicit_func}
    \delta \Delta = \paren{\sum_i \frac{\partial G}{\partial \Delta}}^{-1}\paren{N \delta\alpha_{apccv} -\sum_i \frac{\partial G}{\partial q_{i\emptyset}}\delta q_{i\emptyset}}.
\end{equation}
This term must be accounted for when we take the variations for each subset. Operationally, the total variation becomes 
\begin{align}
    \delta N_S   
    &= \paren{\sum_j  \frac{\partial G}{\partial \Delta}}^{-1} \paren{\sum_{i\in S}\frac{\partial G}{\partial \Delta}}  N\delta\alpha_{apccv} + \sum_{i\in S}\paren {\frac{\partial G}{\partial q_{i\emptyset}} - \frac{\partial G}{\partial \Delta}\sqrparen{\paren{\sum_j\frac{\partial G} {\partial \Delta}}^{-1}\sum_{j} \frac{\partial G}{\partial q_{j\emptyset}}}} \delta q_{i\emptyset}.
\end{align}

We use the chain rule to decompose $\delta \alpha_{apccv}$ as we did before, plug in eq.~\eqref{eq:delta_meth} and combine like terms. We then proceed as in the previous section, squaring the total and taking the expected value over the deployment and the calibration sets. We will spare the reader of the algebra, although the analytic form of the derivatives are given in the appendix. 

\subsubsection*{Confidence intervals: from Poisson-Binomial to Negative Binomial}
While we use the Poisson binomial to obtain accurate estimates of the variance, when it comes to constructing confidence intervals, a different model is needed. This is because the Poisson-Binomial is under-dispersed, but the remaining contributions increase the total variance, bringing us out of the under-dispersed regime. As such, intervals derived from the Poisson-Binomial model will likely undercover the true confidence interval. To account for this increase in the dispersion, we instead use a Negative Binomial model, since it is the \textit{de facto} model for over-dispersed count data. Moreover, the Negative Binomial distribution can be thought of as a Poisson-Gamma mixture model. So, if take the viewpoint that our counts are distributed as a Poisson rather than a Poisson-Binomial, and consider our estimates for the mean as noisy estimate where said noise is drawn from a Gamma, then the Negative Binomial model is well justified.

To calculate our intervals we then take a Negative Binomial model with variance given by eq.\eqref{eq:var_decomp} (with the anchored corrections discussed above) and mean given by the sum eq.\eqref{eq:final_est_real} across the relevant subset. The correspond negative binomial then has parameters 
\begin{equation}
    r = \frac{\hat{N}_S^2}{V_S - \hat{N}_S },\qquad p = \frac{r}{r+\hat{N}_S}.
\end{equation}
The corresponding intervals are found by taking the $2.5$ and $97.5$ percentiles. If, however, the data are under-dispersed, we fall back to a Poisson approximation with variance equal to the mean, leading to a conservative estimate.

\begin{appendices}
\subsection*{Appendix: Gradients used to calculate the variances}
Here we collect the gradients used in the calculation of the variances and confidence intervals:

\begin{align*}
    \frac{\del q_{i}}{\del\alpha_{apccv}}&=s_{i}\frac{c_{11}-c_{11}\alpha_{apccv}\paren{c_{11}-c_{01}}}{\paren{c_{11}\alpha_{apccv}+c_{01}\left(1-\alpha_{apccv}\right)}^{2}}+\paren{1-s_{i}}\frac{c_{10}-c_{10}\alpha_{apccv}\paren{c_{10}-c_{00}}}{\paren{c_{10}\alpha_{apccv}+c_{00}\left(1-\alpha_{apccv}\right)}^{2}}\\\frac{\del q_{i}}{\del c_{11}}&=s_{i}\frac{\alpha_{apccv}\paren{c_{11}\alpha_{apccv}+c_{01}\left(1-\alpha_{apccv}\right)}-c_{11}\alpha_{apccv}^{2}}{\paren{c_{11}\alpha_{apccv}+c_{01}\left(1-\alpha_{apccv}\right)}^{2}}\\
    \frac{\del q_{i}}{\del c_{10}}&=\paren{1-s_{i}}\frac{\alpha_{apccv}\paren{c_{10}\alpha_{apccv}+c_{00}\left(1-\alpha_{apccv}\right)}-c_{10}\alpha_{apccv}^{2}}{\paren{c_{10}\alpha_{apccv}+c_{00}\left(1-\alpha_{apccv}\right)}^{2}}\\\frac{\del q_{i}}{\del c_{01}}&=-s_{i}\frac{c_{11}\alpha_{apccv}\paren{1-\alpha_{apccv}}}{\paren{c_{11}\alpha_{apccv}+c_{01}\left(1-\alpha_{apccv}\right)}^{2}}\\
    \frac{\del q_{i}}{\del c_{00}}&=-\paren{1-s_{i}}\frac{c_{10}\alpha_{apccv}\paren{1-\alpha_{apccv}}}{\paren{c_{10}\alpha_{apccv}+c_{00}\left(1-\alpha_{apccv}\right)}^{2}}\\
    \frac{\del\alpha_{apccv}}{\del \bar{h}}&=\frac{1}{e_{1}-e_{0}}\\
    \frac{\del\alpha_{apccv}}{\del e_{0}}&=\frac{\bar{h} - e_{1}}{\paren{e_{1}-e_{0}}^{2}}\\
    \frac{\del\alpha_{apccv}}{\del e_{1}}&=-\frac{\paren{\bar{h}-e_{0}}}{\paren{e_{1}-e_{0}}^{2}} \\
    \frac{\del G}{\del\Delta}&=\frac{e^{-\Delta}}{\paren{1+\frac{1-q_{i}}{q_{i}}e^{-\Delta}}^{2}}\frac{1-q_{i}}{q_{i}} \\ 
    \frac{\del G}{\del q_{i}} & = \frac{e^{-\Delta}}{\paren{1+\frac{1-q_{i}}{q_{i}}e^{-\Delta}}^{2}}\frac{1}{q_{i}^{2}}
\end{align*}

\end{appendices}

\section*{Data and Code Availability}
The \textit{Quantification Optimization Pipeline} (QuOP), which implements GAPCC
and the APCC(v), ACC, and PCC baselines compared here, is available at
\url{https://github.com/Hadlock-Lab/GAPCC}. The repository includes the scenario
definitions, hyperparameters, and random seeds for all four experiments reported
above, together with scripts that regenerate every figure from raw model output. 
The software is separately licensed under the Institute for Systems Biology Noncommercial Research Software License and is not covered by the article's CC BY license. See the repository LICENSE file for terms.

Experiment 1 uses synthetic data generated by code in the repository; no
external data are required. Experiment 2 uses the CDC Diabetes Health
Indicators dataset, available from the UCI Machine Learning Repository as
dataset 891 (\url{https://doi.org/10.24432/C53919}); the release analyzed here
contained 253,680 records. Experiments 3 and 4 use the same CDC Diabetes Health
Indicators dataset, resampled to the calibration and deployment prevalences
described in the text for Experiment 3 and score-tilted as described for
Experiment 4; no proprietary or restricted data are involved.

\subsubsection*{Declaration of Interests}
AB, AR and JH are inventors on a provisional patent application related to the methods described in this manuscript, filed through the Institute of Systems Biology. All other authors declare that they have no competing interests.

\subsubsection*{Author Contributions}
AB: Conceptualization of GAPCC design, derivation of mathematics, experiments design and implementation, development of code for QuOP and GAPCC, manuscript preparation. JR: experiment design and validation for QuOP and GAPCC, contributions to manuscript preparation. AR: design and model code for a preliminary CKD use case. SM: contributions to model code for a preliminary CKD use case. QW: contributions to model code for a preliminary CKD use case, and GitHub repository and testing for QuOP and GAPCC. TO: code support for a preliminary CKD use case. NR: conceptual design for preliminary CKD use case and manuscript review. LP: code support for a preliminary CKD use case. LH: conceptualization of the preliminary CKD use case, funding acquisition. PTH: preparation and review of manuscript. JH: corresponding author, conceptualization of GAPCC design, experiment design, manuscript preparation, funding acquisition.

\bibliographystyle{ieeetr}
\bibliography{quop}

\end{document}